\documentclass{aa}  
\usepackage{natbib}
\usepackage{CJK}
\usepackage{graphicx}
\usepackage{txfonts}
\usepackage{lscape}
\usepackage{longtable} 
\usepackage{threeparttable}
\usepackage{booktabs}
\usepackage{float}
\usepackage{ulem}
\usepackage{array} 
\usepackage{rotating}
\usepackage[figuresright]{rotating}
\usepackage{multirow}
\usepackage{url}
\usepackage{appendix}
\usepackage{subfigure}
\usepackage[colorlinks=true, linkcolor=blue, citecolor=blue, urlcolor=blue]{hyperref}
\usepackage{amsmath}

\def\vlsr  {\ifmmode {V_{\rm LSR}}\else {$V_{\rm LSR}$}\fi}

\begin{document}

\title{Methoxymethanol and ethylene glycol in NGC 6334I:
disentangling conformer populations from structural-isomer chemistry
      \thanks{Corresponding authors: \\ 
                  Xuefang Xu, \email{xuefang\_xu@cqu.edu.cn} \\
                  Shanghuo Li, \email{shli@nju.edu.cn}\\
                  Qian Gou, \email{qian.gou@cqu.edu.cn}}}

\author{Chunguo Duan\inst{1,2}, 
            Xuefang Xu\inst{1,3}, 
            Shanghuo Li\inst{4,5}, 
            Qian Gou\inst{1,3}, 
            Laurent Pagani\inst{6}, 
            Jun Kang\inst{1}, 
            Jiaxin Du\inst{1}}  
 
\institute{School of Chemistry and Chemical Engineering, Chongqing University, Chongqing 401331, China
\and School of Chemistry and Chemical Engineering, Changji University, Changji 831100, China
\and Chongqing Key Laboratory of Chemical Theory and Mechanism, Chongqing University, Chongqing 401331, China   
\and School of Astronomy and Space Science, Nanjing University, Nanjing, China
\and Key Laboratory of Modern Astronomy and Astrophysics, Nanjing University, Ministry of Education, Nanjing, China  
\and LUX, Observatoire de Paris, PSL Research University, CNRS, Sorbonne Universités, 75014 Paris, France
}
 
\abstract
{
Methoxymethanol (CH$_3$OCH$_2$OH, MOM) and ethylene glycol ((CH$_2$OH)$_2$, EG) are structural isomers associated with methanol-related ice chemistry, while the aGg$'$ and gGg$'$ conformers of EG provide an additional probe of conformational populations and thermal processing. We use ALMA Band 6 observations to investigate MOM and both EG conformers toward 12 positions across the MM1 and MM2 hot-core components of NGC 6334I. Molecular column densities were derived through a uniform LTE analysis, with CH$_3$OH inferred independently from CH$_3$$^{18}$OH and used as a common chemical reference. The observed aGg$'$/gGg$'$ ratios span 9.37 to 22.96 and show no simple dependence on the adopted excitation temperature. The two EG conformers nevertheless show closely similar spatial distributions and strongly correlated column densities, indicating that their internal population variations do not dominate the chemical contrast between MOM and EG. For the structural-isomer comparison, we therefore use EG$_{\rm a+g}$, the summed column density of the two observed EG conformers. The mean MOM/CH$_3$OH ratios are comparable in MM1 and MM2, at8.67$\times$10$^{-2}$ and 9.37$\times$10$^{-2}$, respectively, whereas the mean EG$_{\rm a+g}$/CH$_3$OH ratio decreases from 5.34$\times$10$^{-2}$ to 1.48$\times$10$^{-2}$. The enhanced MOM-to-EG contrast toward MM2 is therefore associated primarily with lower EG$_{\rm a+g}$/CH$_3$OH ratios rather than with higher MOM/CH$_3$OH ratios. Laboratory studies and hot-core chemical models provide a plausible framework in which the two C$_2$H$_6$O$_2$ structural isomers follow different radical pathways and respond differently to subsequent thermal processing. These results separate conformer-population effects within EG from the structural-isomer chemistry and indicate that the local C$_2$H$_6$O$_2$ differentiation in NGC 6334I retains information on pathway-dependent formation and thermal processing rather than simply tracing the underlying methanol-related chemical reservoir.
}

\titlerunning{Methoxymethanol and ethylene glycol in NGC 6334I} \authorrunning{Duan et al.}\maketitle

\section{Introduction}
\label{sec:intro}

Complex organic molecules (COMs) are widely observed in hot cores and hot corinos, where the progressive heating of icy grain mantles enhances radical mobility and surface chemistry before releasing molecular material into the gas phase \citep{Herbst2009,Jorgensen2020}. Their observed abundances therefore reflect the combined effects of grain-surface formation, ice composition, thermal processing, desorption, and subsequent gas-phase chemistry \citep{Garrod2006,Garrod2008,Garrod2013,Garrod2022}. Spatially resolved abundance measurements of chemically related species can thus provide sensitive probes of local chemical differentiation within individual protostellar systems.

Comparisons involving structural isomers and conformers provide complementary, but physically distinct, information on interstellar molecular populations. Structural isomers share the same molecular formula but differ in their bonding connectivity. Because they are not generally expected to interconvert efficiently under interstellar conditions, their relative abundances can retain information on the chemical processes that favour the formation or destruction of one isomer over another. Conformers, by contrast, are different geometrical arrangements of the same molecule and may interconvert without changing the atomic connectivity. If conformational interconversion is sufficiently efficient, their relative populations may approach a thermally regulated distribution that depends on their conformational energy separation and local physical conditions. Departures from such a distribution may therefore indicate that the observed populations are not controlled solely by the present-day excitation conditions. 

The C$_2$H$_6$O$_2$ system provides a useful case for examining these two levels of molecular differentiation within the same chemical family. Methoxymethanol (CH$_3$OCH$_2$OH, hereafter MOM) and ethylene glycol ((CH$_2$OH)$_2$, hereafter EG) are structural isomers that have both been identified in interstellar sources and are associated with methanol-related ice chemistry. EG further introduces a conformational dimension, with the aGg$'$ and gGg$'$ conformers \citep{Christen2001,Melosso2020} providing an opportunity to examine how conformer populations vary across different physical environments. Comparing their relative populations with thermal-equilibrium expectations can therefore help assess whether local excitation conditions alone are sufficient to account for the observed conformational distribution.

MOM and EG are both associated with methanol-related grain-surface chemistry, but the two species need not respond in the same way to changes in the underlying ice chemistry or subsequent thermal processing. MOM has been proposed to form through recombination of CH$_3$O and CH$_2$OH radicals, whereas EG is commonly associated with CH$_2$OH + CH$_2$OH recombination and reaction sequences within the CO-H$_2$CO-CH$_3$OH hydrogenation network \citep{McGuire2017,Garrod2022}. Thus, although both molecules are chemically connected to the broader methanol-forming network, their relative abundances may respond differently to changes in radical availability and thermal processing. CH$_3$OH therefore provides a useful common reference for testing whether variations in MOM and EG primarily follow changes in the methanol-related chemical reservoir or instead reflect processes that affect the two C$_2$H$_6$O$_2$ isomers differently.

NGC 6334I provides a particularly suitable environment for examining these questions because it contains multiple chemically rich hot-core components with pronounced spatial differentiation, most notably MM1 and MM2 \citep{Brogan2016}. The first interstellar detection of MOM was reported toward this source, where its abundance and spatial distribution were discussed in relation to methanol and EG \citep{McGuire2017}. Subsequently, spatially resolved studies have shown that MM1 and MM2 exhibit substantial position-to-position variations in the abundances of several complex organic molecules \citep{ElAbd2019,Ligterink2020}, demonstrating that source-averaged measurements can mask important local chemical differences. For the C$_2$H$_6$O$_2$ system, however, interpreting such differentiation requires separating two effects that may otherwise be conflated: variations in the conformational populations of EG and variations in the relative abundances of the two structural isomers. Distinguishing these effects is necessary to determine whether the observed MOM–EG contrast primarily reflects conformer-population changes or differences in how the two isomers respond to local chemical and physical conditions.

In this work, we use Atacama Large Millimeter/submillimeter Array (ALMA) Band 6 observations to investigate MOM and the aGg$'$ and gGg$'$ conformers of EG across 12 positions in NGC 6334I. Two related questions are addressed. First, are the relative populations of the two observed EG conformers consistent with thermal regulation at the local excitation temperatures? Second, does the spatial differentiation between MOM and EG primarily reflect variations in EG conformer populations, or a genuine difference in the behaviour of the two C$_2$H$_6$O$_2$ structural isomers? The first question is examined by comparing the observed aGg$'$/gGg$'$ population ratios with thermal-equilibrium expectations. For the second, the CH$_3$OH column density is derived independently from CH$_3$$^{18}$OH and used as a common chemical reference to compare the behaviour of MOM and the two observed EG conformers. The resulting abundance patterns are then considered in the context of laboratory studies and warm-up chemical models to assess how pathway-dependent formation and subsequent thermal processing may contribute to the local C$_2$H$_6$O$_2$ differentiation. The observations and analysis are described in Sect.~\ref{sec:obs}, the results are presented in Sect.~\ref{sec:res}, the discussion is given in Sect.~\ref{sec:dis}, and the main conclusions are summarized in Sect.~\ref{sec:sum}.

\section{Observations and analysis}
\label{sec:obs}

\begin{figure}[!htp]
  \centering
  \includegraphics[width=0.35\textwidth]{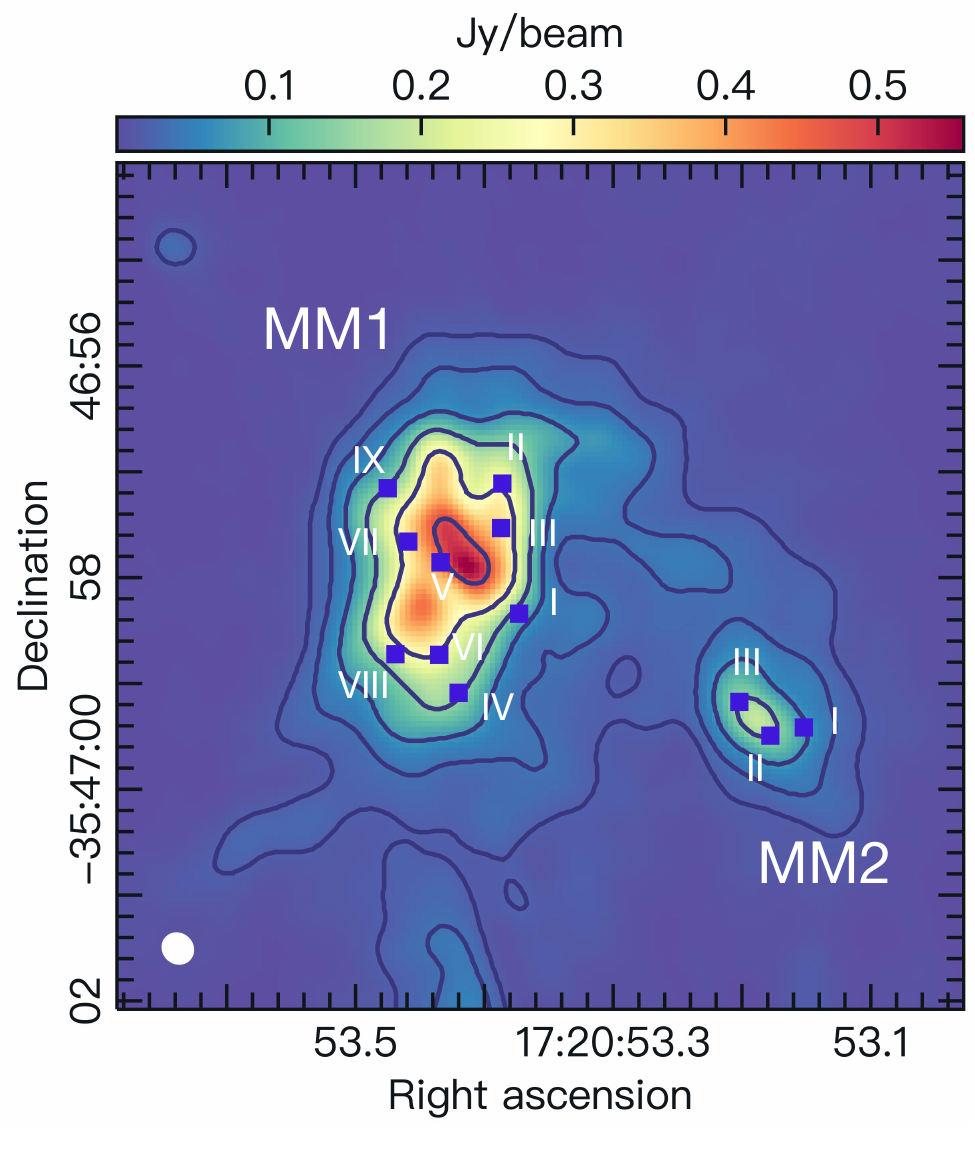}
  \caption{
1.3 mm continuum image of NGC~6334I from the ROMA survey. The blue squares mark the 12 spectral extraction positions adopted in this work, including nine positions in MM1 and three in MM2. The contour levels are $(10, 20, 40, 80, 150, 260)\times\sigma$, where $\sigma=1.78$\,mJy\,beam$^{-1}$. The white ellipse in the lower-left corner indicates the synthesized beam of $0\farcs29\times0\farcs28$, with a position angle of $29.0\degr$.
  }
  \label{fig:cont_pos}
\end{figure}

\begin{table*}[htp]
\centering
\small
\setlength{\tabcolsep}{5pt}
\renewcommand{\arraystretch}{1.05}
\caption{
Spectral-extraction positions and
parameters
adopted for the LTE analysis toward NGC 6334I.
The extraction coordinates follow \citet{ElAbd2019}
and \citet{Ligterink2020}.
}
\label{tab:physical_parameters}
\begin{tabular}{@{}lcccccccc@{}}
\hline
Position &
R.A. &
Decl. &
$T_{\rm ex}$ &
$V_{\rm LSR}$ &
\multicolumn{4}{c}{
$\Delta V$ (km~s$^{-1}$)
} \\
\cline{6-9}
&
(hh:mm:ss) &
(dd:mm:ss) &
(K) &
(km~s$^{-1}$) &
$aGg'$-EG &
$gGg'$-EG &
MOM &
CH$_3^{18}$OH \\
\hline
MM1-I
& 17:20:53.373 & $-35$:46:58.341 & 135 & $-7.0$
& 3.0
& 2.9
& 3.1
& 3.6 \\
MM1-II
& 17:20:53.386 & $-35$:46:57.112 & 175 & $-5.0$
& 3.5
& 3.1
& 3.7
& 4.1 \\
MM1-III
& 17:20:53.387 & $-35$:46:57.533 & 225 & $-5.2$
& 3.1
& 3.3
& 2.9
& 4.5 \\
MM1-IV
& 17:20:53.420 & $-35$:46:59.088 & 150 & $-8.2$
& 3.9
& 2.5
& 2.5
& 3.8 \\
MM1-V
& 17:20:53.434 & $-35$:46:57.856 & 285 & $-4.4$
& 2.6
& 3.2
& 2.4
& 2.9 \\
MM1-VI
& 17:20:53.435 & $-35$:46:58.731 & 190 & $-7.0$
& 3.3
& 2.9
& 2.2
& 3.2 \\
MM1-VII
& 17:20:53.460 & $-35$:46:57.661 & 185 & $-4.8$
& 2.9
& 2.5
& 2.5
& 3.3 \\
MM1-VIII
& 17:20:53.469 & $-35$:46:58.724 & 150 & $-6.8$
& 2.8
& 2.7
& 2.3
& 3.7 \\
MM1-IX
& 17:20:53.476 & $-35$:46:57.156 & 150 & $-5.0$
& 2.6
& 3.9
& 2.4
& 2.6 \\
\hline
MM2-I
& 17:20:53.152 & $-35$:46:59.416 & 150 & $-9.0$
& 2.5
& 1.7
& 3.2
& 2.4 \\
MM2-II
& 17:20:53.178 & $-35$:46:59.494 & 200 & $-9.0$
& 2.3
& 1.4
& 2.8
& 3.1 \\
MM2-III
& 17:20:53.202 & $-35$:46:59.175 & 180 & $-7.8$
& 2.5
& 1.5
& 2.6
& 2.9 \\
\hline
\end{tabular}
\tablefoot{

The adopted emitting sizes of $aGg'$-EG, $gGg'$-EG,
MOM, and CH$_3^{18}$OH are $1\farcs6$, $1\farcs5$,
$2\farcs4$, and $3\farcs5$ arcsec in MM1, and $0\farcs6$,
$0\farcs6$, $0\farcs8$, and $1\farcs7$ arcsec in MM2, respectively.
For each species, the same emitting size was adopted
for all extraction positions within each hot-core
component.
}
\end{table*}

\subsection{Observations and data reduction}
\label{sec:obs_data}

NGC 6334I was observed with the Atacama Large Millimeter/submillimeter Array (ALMA) in Band 6 (1.3 mm) as part of the Revealing the Origin of Multiplicity in High-Mass Protostellar Clusters with ALMA (ROMA) survey (Project ID: 2021.1.00713.S; PI: S. Li; \citealt{Li2025}). The observations were carried out with the 12 m array in the C-5 and C-8 configurations. In this work, we use the C-5 spectral-line cubes for the molecular-line analysis and the ROMA 1.3 mm continuum image to identify the compact structures and define the spectral extraction positions (Fig.~\ref{fig:cont_pos}). Further details of the observations, calibration, and imaging are given by \citet{Li2025}.

The C-5 observations were obtained on 2022 August 9 using 44 antennas, with projected baseline lengths ranging from 15 to 1301 m. The correlator was configured with four spectral windows centred at 217.806, 220.577, 232.194, and 234.314 GHz. Each spectral window had a bandwidth of 1.875 GHz and a channel spacing of 976.6 kHz, corresponding to a velocity spacing of approximately 1.3 km s$^{-1}$. The total on-source integration time toward NGC 6334I was 1.5 min. The observations were referenced to the phase centre $(\alpha_{\rm ICRS},\delta_{\rm ICRS}) = (17^{\rm h}20^{\rm m}53\fs418, -35\degr46\arcmin58\farcs330)$.

We used the reduced data products from the ROMA survey
\citep{Li2025}, without independently reducing the raw
ALMA data.
The data were calibrated and imaged using the Common
Astronomy Software Applications package (CASA;
version 6.4.1-12; \citealt{McMullin2007}).
The quasar J1617-5848 was used for bandpass and flux
calibration, while J1713-3418 was used for phase
calibration. Line-free channels were identified to
construct the continuum dataset and to subtract the
continuum emission from the spectral-line data.
Phase-only self-calibration was performed on the
continuum data with a minimum solution interval of 6~s,
and the resulting calibration solutions were subsequently
applied to the spectral-line data. Imaging was performed
with the CASA task \texttt{tclean} using Briggs weighting
with a robust parameter of 0.5.

\subsection{Spectral extraction and LTE analysis}
\label{sec:analysis}

Spectra were extracted at 12 positions toward NGC 6334I,
comprising nine positions in MM1 and three in MM2
(Fig.~1). The extraction coordinates and the
position-dependent parameters adopted for the LTE
analysis are listed in Table~\ref{tab:physical_parameters}.
The coordinates follow the multi-position studies of
\citet{ElAbd2019} and \citet{Ligterink2020}.
At each position, we analysed MOM, the aGg$'$ and
gGg$'$ conformers of EG, and CH$_3^{18}$OH.
Spectroscopic information for all species was taken
from the Cologne Database for Molecular Spectroscopy (CDMS; \citealt{Muller2001,Muller2005,Endres2016}).
The corresponding spectroscopic data are based on
the laboratory studies of \citet{Motiyenko2018} for MOM,
\citet{Christen1995,Christen2003} for aGg$'$-EG,
\citet{Christen2001,Muller2004} for gGg$'$-EG,
and \citet{Fisher2007} for CH$_3^{18}$OH.
The partition functions were taken from the
corresponding CDMS entries.

The spectra were modelled under the assumption of local
thermodynamic equilibrium (LTE) using CLASS/Weeds
\citep{Maret2011} within GILDAS, with the column-density
fits refined using CLASS/ADJUST. The LTE model is specified
by source size ($\theta$), linewidth ($\Delta V$),
systemic velocity ($V_{\rm LSR}$), excitation temperature
($T_{\rm ex}$), and total column density ($N_{\rm t}$).
To minimise degeneracies, only $N_{\rm t}$ was varied
in the final fits. For each species, the emitting size was determined by fitting separate two-dimensional Gaussians to the integrated intensity (moment 0) map of MM1 and MM2 using CASA for a single representative transition: the $22_{2,20}-21_{3,19}$ transition at 217844.0 MHz ($E_{\rm u}$ = 127.4 K) for aGg$'$-EG, the $22_{2,20}-21_{2,19}$ transition at 217539.7 MHz ($E_{\rm u}$ = 126.6 K) for gGg$'$-EG, the $22_{4,18}-21_{4,17}$ transition at 235119.0 MHz ($E_{\rm u}$ = 137.1 K) for MOM, and the $5_{2,3}-4_{2,2}$ transition at 231864.5 MHz ($E_{\rm u}$ = 55.8 K) for CH$_3^{18}$OH. The geometric mean of the deconvolved major and minor axes,
$\theta = \sqrt{\theta_{\rm maj}\theta_{\rm min}}$,
was adopted as the emitting size in the LTE analysis.
For each species, the emitting size was held fixed across
all extraction positions within the same hot-core component.
The adopted emitting sizes are given in the notes to
Table~\ref{tab:physical_parameters}.
While the spectral extraction strategy follows those of
\citet{ElAbd2019} and \citet{Ligterink2020}, our approach
accounts for species- and component-dependent emitting
sizes in the beam-filling correction, rather than
assuming beam-filling emission as in \citet{Ligterink2020}.
Accurate estimates of the emitting sizes are important
for deriving reliable molecular column-density ratios~\citep{Nazari2024}.
For each molecular species at each extraction position,
the linewidth ($\Delta V$) was determined by averaging
the full widths at half maximum (FWHMs) of all selected
unblended transitions of that species.
The resulting linewidths were held fixed during the
column-density fits and are listed in
Table~\ref{tab:physical_parameters}.
The systemic velocity ($V_{\rm LSR}$) was fixed
individually for each position.

The excitation temperatures were adopted from the
position-dependent values reported by
\citet{ElAbd2019} and \citet{Ligterink2020}.
In those studies, the brightness temperatures of optically
thick molecular lines were used to estimate representative
excitation temperatures under the assumption of
beam-filling emission.
We therefore adopted the same $T_{\rm ex}$ for MOM,
both EG conformers, and CH$_3^{18}$OH at a given
position, while their column densities were determined
independently.

Only transitions detected above $3\sigma$, unblended
or only minimally blended, and optically thin were
used to constrain the column densities.
The partition function of CH$_3^{18}$OH already includes contributions from torsionally excited states, whereas those of $aGg'$-EG, $gGg'$-EG, and MOM account only the ground-states. Therefore, the column densities of $aGg'$-EG, $gGg'$-EG, and MOM have been corrected by the vibrational correction factor ($f_{vib}$), which was calculated using the following formula \citep{McGuire2017}:
\begin{equation}
f_{vib} = \prod_{i=1}^{3N-6} \frac{1}{1 - e^{-h\nu_i/k_{\rm B}T}}.
\end{equation}
where $h$ is Planck’s constant, $k_{\rm B}$ is Boltzmann’s constant, $v_{\rm i}$ is the vibrational frequency of mode $i$, and $T$ is the temperature.

\begin{figure}[!htp]
  \centering
  \includegraphics[width=0.5\textwidth]{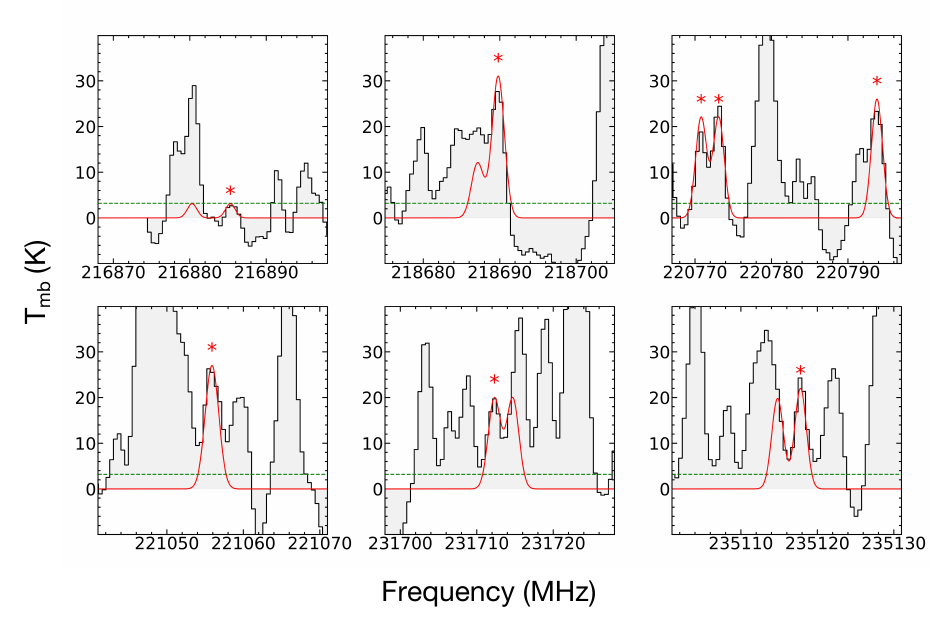}
  \caption{Representative spectra of CH$_3$OCH$_2$OH (MOM) toward position MM1-VIII. The observed and synthetic LTE spectra are shown in black and red, respectively. The green dashed lines indicate the $3\sigma$ noise levels. Transitions marked with an asterisk were used in the \texttt{ADJUST} column-density determination.
  }
  \label{fig:spec_ch3och2oh}
\end{figure}

\begin{figure}[!htp]
  \centering
  \includegraphics[width=0.5\textwidth]{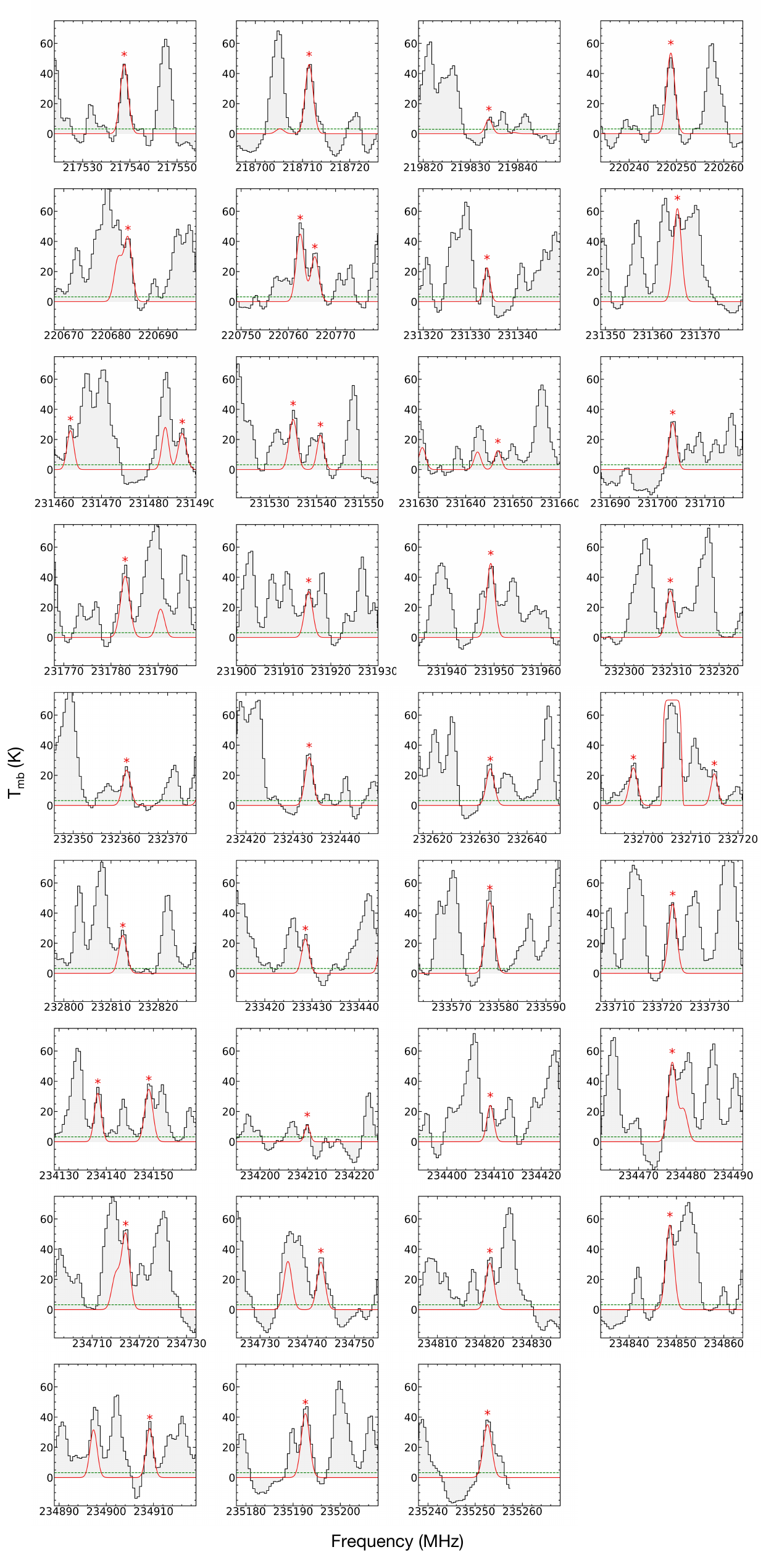}
  \caption{
  Same as Fig.~\ref{fig:spec_ch3och2oh}, but for gGg$'$-EG
  toward MM1-VIII.
  }
  \label{fig:spec_ggg}
\end{figure}

\begin{figure}[!htp]
  \centering
  \includegraphics[width=0.5\textwidth]{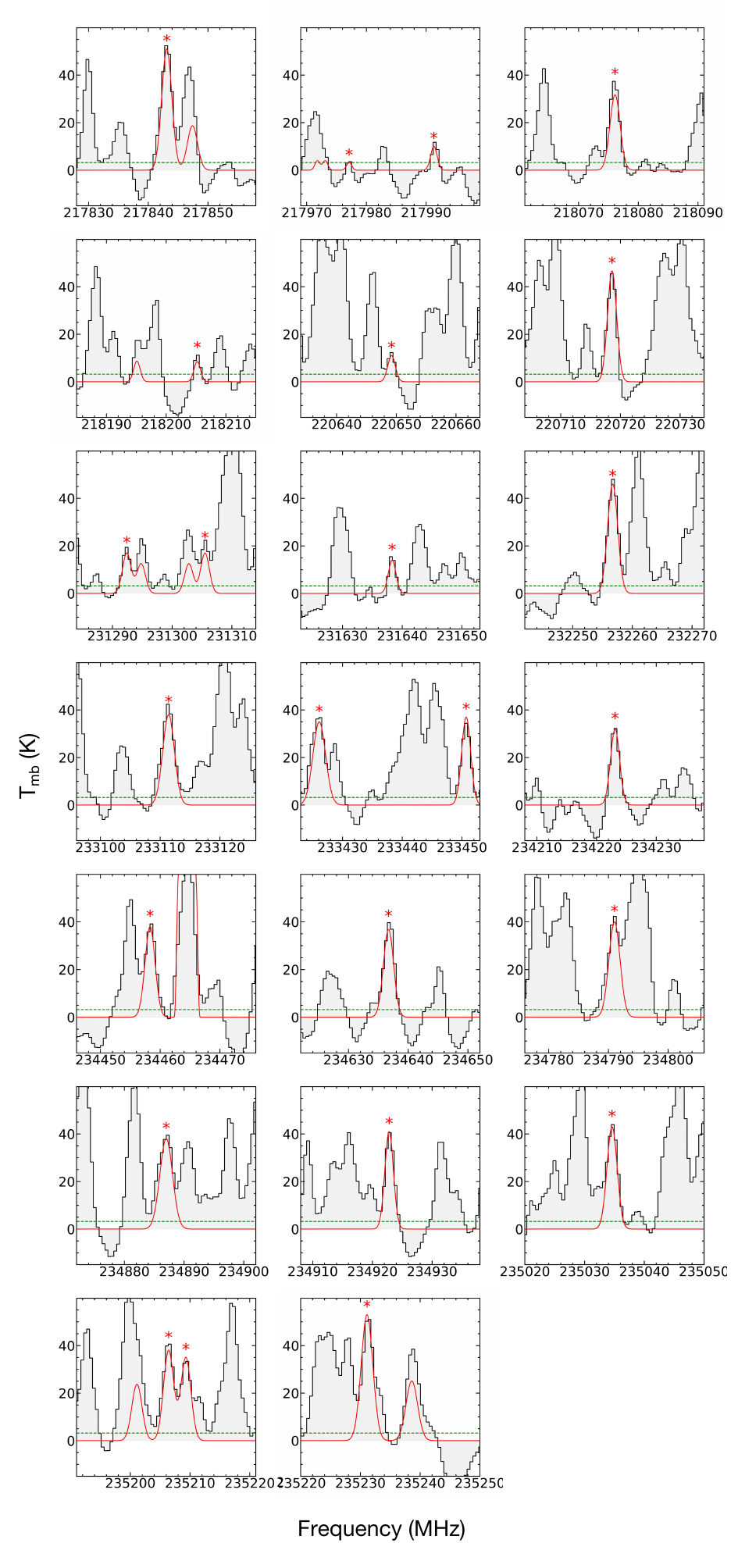}
  \caption{
  Same as Fig.~\ref{fig:spec_ch3och2oh}, but for the optically thin
  transitions of aGg$'$-EG toward MM1-VIII.
  }
  \label{fig:spec_agg_thin}
\end{figure}

Representative spectra of MOM and the two EG conformers
toward MM1-VIII are shown in Figs.~\ref{fig:spec_ch3och2oh}-\ref{fig:spec_agg_thin}.
Optically thick transitions of $aGg'$-EG were excluded
from the column-density determination and are presented
separately in Appendix~\ref{app:agg_thick} as consistency checks.
Representative CH$_3^{18}$OH spectra toward MM1-VIII
are shown in Appendix~\ref{app:ch3oh18}.
The observed and synthetic LTE spectra of MOM and both
EG conformers toward MM2-I, MM2-II, and MM2-III are
provided as supplementary material available through
Zenodo (see Data availability).

Because the $aGg'/gGg'$ column-density ratio is central
to the conformer analysis, we tested its sensitivity
to the adopted $T_{\rm ex}$.
For each position, the column densities of both EG
conformers were re-derived using $0.8T_{\rm ex}$,
$T_{\rm ex}$, and $1.2T_{\rm ex}$, where $T_{\rm ex}$
is the excitation temperature adopted in Table~\ref{tab:physical_parameters}.
Across the 12 positions, the derived conformer ratios
vary by no more than approximately 1.1\% relative
to the values obtained at the adopted $T_{\rm ex}$,
indicating that the conformer comparison is robust
against moderate changes in the adopted excitation
temperature.
The position-by-position results are shown in Appendix~\ref{app:Tex}.

CH$_3$OH is used only as a reference species for the column-density comparisons. Because transitions of the main isotopologue can be affected by high optical depth toward hot-core positions, its column density was inferred from CH$_3$$^{18}$OH rather than determined directly:
\begin{equation}
N({\rm CH_3OH}) =
\left(\frac{^{16}{\rm O}}{^{18}{\rm O}}\right)
N({\rm CH_3^{18}OH}).
\label{eq:methanol}
\end{equation}
The oxygen-isotope ratio was estimated from the Galactic gradient
\begin{equation}
\frac{^{16}{\rm O}}{^{18}{\rm O}}
= (58.80 \pm 11.80)D_{\rm GC} + (37.10 \pm 82.60),
\label{eq:oxygen_ratio}
\end{equation}
where $D_{\rm GC}$ is the Galactocentric distance in kpc
\citep{Gardner1981,Wilson1994,Wilson1999}. Adopting
$D_{\rm GC}=7$~kpc for NGC~6334I
\citep{Liu2020,Duan2025} gives
$^{16}$O/$^{18}$O = 448.7 $\pm$ 116.8. This ratio was applied to
the CH$_3$$^{18}$OH column densities at all positions. Uncertainties were propagated from both the CH$_3$$^{18}$OH fits and the adopted oxygen-isotope ratio. Because the same $^{16}$O/$^{18}$O ratio is applied to all positions, its uncertainty represents a common multiplicative systematic uncertainty in the CH$_3$OH-normalised ratios. It therefore affects their absolute scale but not the relative position-to-position variations or the MM1--MM2 comparison. The resulting column densities and column-density ratios are presented in Sect.~\ref{sec:columns_ratios}.

\subsection{EG conformer population analysis}
\label{sec:eg_conformer}

To assess whether the observed relative populations of aGg$'$-EG and gGg$'$-EG are compatible with thermal regulation, we calculated the expected aGg$'$/gGg$'$ population ratio as a function of temperature.

Under conformational thermal equilibrium,
the relative populations of the two conformers follow
from the Boltzmann weighting of their conformer-specific
partition functions (e.g. \citealt{Medvedev2009})
and can be expressed as
\begin{equation}
\frac{N_{\rm aGg'-EG}}{N_{\rm gGg'-EG}}
=
\frac{Q_a(T)}{Q_g(T)}
\exp\left(\frac{\Delta E}{k_{\rm B}T}\right),
\label{eq:eg_conformer}
\end{equation}
where $Q_a(T)$ and $Q_g(T)$ are the conformer-specific
partition functions and $\Delta E=E_g-E_a$ is the
energy separation between gGg$'$-EG and aGg$'$-EG.

The conformer-specific partition functions were taken from CDMS. Because the CDMS partition functions treat each conformer as an independent species with its own ground state as the zero of energy, the relative conformational energy must be included explicitly in the Boltzmann factor. The primary thermal-equilibrium reference adopts the spectroscopic energy separation of approximately 200 cm$^{-1}$ ($\sim 287.8$ K) used in the CDMS entry. To test the sensitivity of the predicted conformer ratio to the adopted energy separation, we also calculated a density functional theory (DFT)-based sensitivity reference using the zero-point-energy-corrected value of $\Delta E$ = 172.7 K derived in Appendix~\ref{app:qchem}. The same CDMS partition functions were used in both calculations.

Equation~\ref{eq:eg_conformer} was evaluated over the temperature range sampled by the 12 positions. The adopted $T_{\rm ex}$ at each position was used as the observational temperature reference, and the measured $N_{\rm aGg'-EG}$/$N_{\rm gGg'-EG}$ ratios were compared with the CDMS-based thermal-equilibrium reference. The DFT-based reference was used only to assess the sensitivity of this comparison to the adopted conformational energy separation. This analysis tests whether the observed conformer populations are compatible with thermal regulation without assuming that conformational equilibrium is established in the emitting gas.

\begin{figure*}[!htp]
\centering
\includegraphics[width=0.95\textwidth]{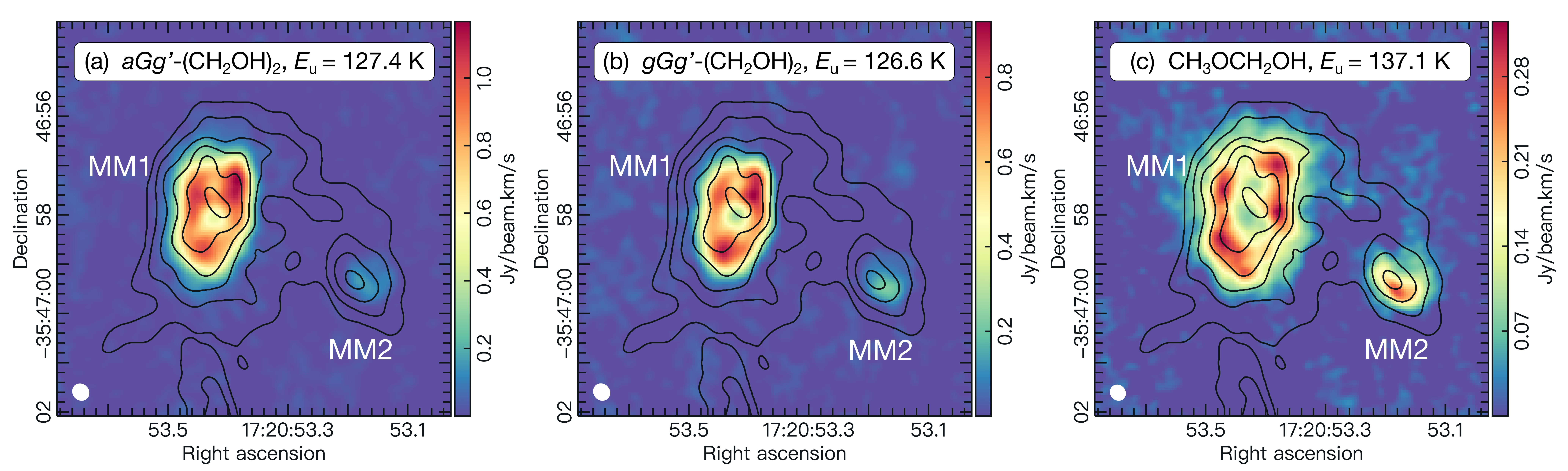}
\caption{
Integrated intensity maps of representative transitions
of (a) aGg$'$-EG
($22_{2,20}-21_{3,19}$, $\nu=217844.0$~MHz),
(b) gGg$'$-EG
($22_{2,20}-21_{2,19}$, $\nu=217539.7$~MHz),
and (c) CH$_3$OCH$_2$OH (MOM)
($22_{4,18}-21_{4,17}$, $\nu=235119.0$~MHz)
toward NGC~6334I.
The upper-state energy of each transition is indicated
in the corresponding panel.
The LSR velocity ranges used for the integration
are $-9.4$ to $-5.1$, $-10.1$ to $-4.3$, and $-9.2$ to $-4.5$~km~s$^{-1}$
for panels (a), (b), and (c), respectively.
Black contours show the 1.3 mm continuum emission. The white ellipse marks the synthesized beam, as in Fig.~\ref{fig:cont_pos}.
}
\label{fig:distribution}
\end{figure*}

\begin{figure*}[!htp]
\centering
\includegraphics[width=0.8\textwidth]{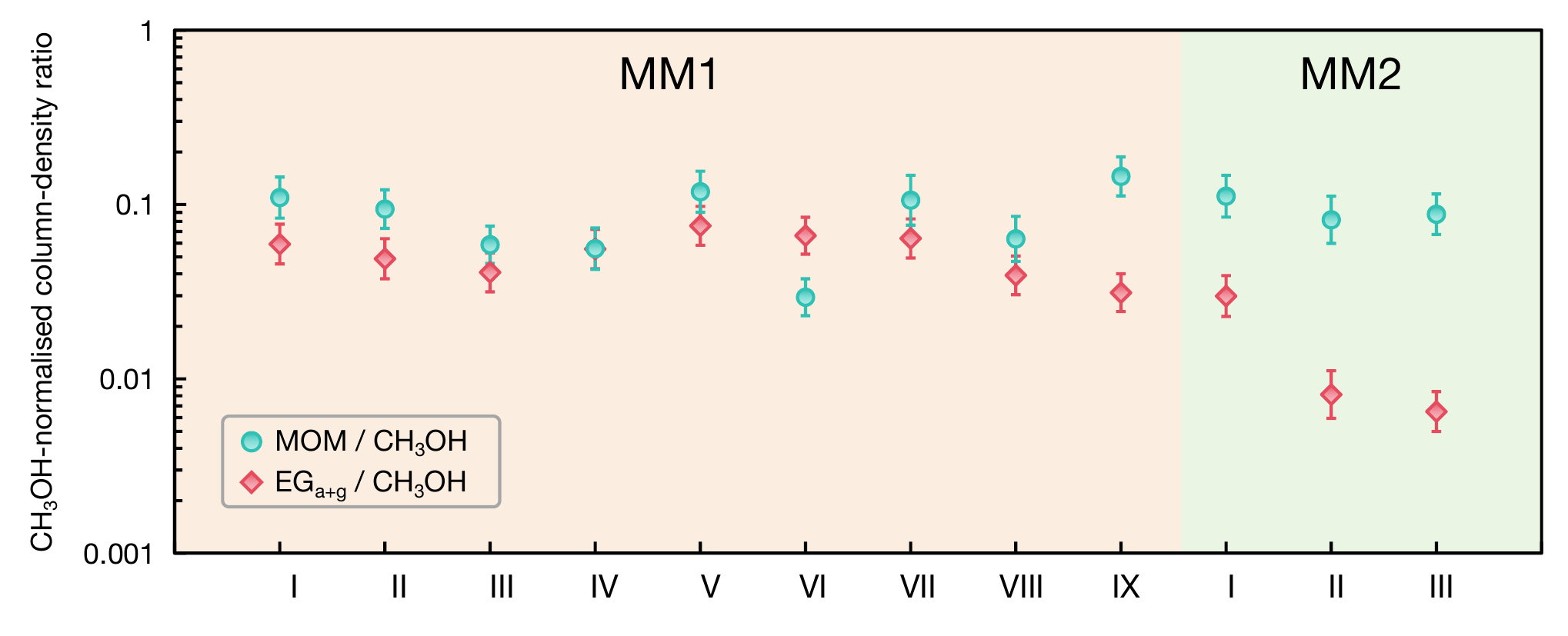}
\caption{
CH$_3$OH-normalised column-density ratios of CH$_3$OCH$_2$OH (MOM), and EG$_{\rm a+g}$ across the 12 extraction positions in NGC 6334I, where EG$_{\rm a+g}$ denotes the summed column density of the aGg$'$ and gGg$'$ conformers observed in this work. The shaded regions indicate the MM1 and MM2 positions.
}
\label{fig:ch3oh_ratios}
\end{figure*}

\begin{table}[!htp]
\centering
\small
\setlength{\tabcolsep}{2.5pt}
\renewcommand{\arraystretch}{1.05}
\caption{
Derived column densities of CH$_3$OCH$_2$OH (MOM), the two EG conformers, and CH$_3$OH toward NGC 6334I.
}
\label{tab:columns}
\begin{tabular}{@{}lcccc@{}}
\hline\hline
Position &
\multicolumn{3}{c}{$N_{\rm t}$ ($10^{17}$ cm$^{-2}$)} &
$N({\rm CH_3OH})$ \\
\cline{2-4}
&
aGg$'$-EG &
gGg$'$-EG &
MOM &
($10^{19}$ cm$^{-2}$) \\
\hline
MM1-I    & $15.84\pm1.34$  & $1.59\pm0.07$ & $32.12\pm3.74$  & $2.93\pm0.85$ \\ 
MM1-II   & $30.59\pm3.54$  & $2.90\pm0.33$ & $64.74\pm4.83$  & $6.87\pm1.93$ \\ 
MM1-III  & $40.20\pm4.42$  & $4.29\pm0.23$ & $63.99\pm3.26$  & $10.90\pm2.99$ \\
MM1-IV   & $19.38\pm1.28$  & $1.71\pm0.13$ & $21.19\pm2.51$  & $3.80\pm1.10$ \\ 
MM1-V    & $33.93\pm4.34$  & $2.26\pm0.17$ & $56.77\pm9.36$  & $4.80\pm1.27$ \\ 
MM1-VI   & $37.19\pm2.74$  & $3.66\pm0.30$ & $18.00\pm1.39$  & $6.15\pm1.63$ \\ 
MM1-VII  & $28.86\pm2.48$  & $2.76\pm0.15$ & $52.29\pm14.09$ & $4.94\pm1.39$ \\ 
MM1-VIII & $21.19\pm2.35$  & $2.04\pm0.12$ & $37.60\pm8.14$  & $5.92\pm1.60$ \\ 
MM1-IX   & $11.66\pm1.00$  & $0.51\pm0.07$ & $56.52\pm6.55$  & $3.90\pm1.05$ \\ 
MM2-I    & $6.55\pm0.90$   & $0.37\pm0.03$ & $25.90\pm3.98$  & $2.32\pm0.65$ \\ 
MM2-II   & $4.58\pm0.71$   & $0.22\pm0.01$ & $48.31\pm6.72$  & $5.92\pm2.00$ \\ 
MM2-III  & $2.69\pm0.33$   & $0.24\pm0.04$ & $39.84\pm5.40$  & $4.53\pm1.24$ \\ 
\hline
\end{tabular}

\tablefoot{
The CH$_3$OH column densities were inferred from CH$_3^{18}$OH
following Sect.~\ref{sec:analysis}.
}
\end{table}

\section{Results}
\label{sec:res}

\subsection{Spatial distributions}
\label{sec:maps}

Fig.~\ref{fig:distribution} shows the integrated intensity distributions of representative transitions of MOM and the two EG conformers. The selected transitions have similar upper-state energies, with $E_{\rm u}=127.4$ K for aGg$'$-EG, 126.6 K for gGg$'$-EG, and 137.1 K for MOM.

The emission from the two EG conformers exhibits closely similar spatial distributions, with both conformers strongly concentrated toward MM1 and showing weaker emission toward MM2. This correspondence is also seen in the column densities derived at the 12 extraction positions: the two conformers are strongly correlated, with a Pearson correlation coefficient of $r$ = 0.97 (Appendix~\ref{app:correlation}). The correlation remains strong when only the nine MM1 positions are considered, indicating that it is not driven solely by the overall MM1--MM2 contrast.

MOM also peaks toward MM1 but shows a more prominent MM2 component than either EG conformer. Thus, the two observed EG conformers vary coherently across the sampled positions, whereas MOM exhibits a different MM1--MM2 distribution.

\subsection{Column densities and CH$_3$OH-normalised ratios}
\label{sec:columns_ratios}

CH$_3$OCH$_2$OH (MOM) and both EG conformers are detected at all 12 extraction positions. The derived column densities are listed in Table~\ref{tab:columns}. The column densities of aGg$'$-EG and gGg$'$-EG span $2.69\times10^{17}$--$4.02\times10^{18}$ cm$^{-2}$ and $2.17\times10^{16}$--$4.29\times10^{17}$ cm$^{-2}$,
respectively, while those of MOM range from $1.80\times10^{18}$ to $6.47\times10^{18}$ cm$^{-2}$. The CH$_3$OH column densities span $2.3\times10^{19}$--$1.1\times10^{20}$ cm$^{-2}$.

For the structural-isomer comparison, we use the summed column density of the two EG conformers analysed in this work, defined as
\begin{equation}
N_{\rm EG_{a+g}}
=
N_{\rm aGg'-EG}+N_{\rm gGg'-EG},
\label{eq:EGtotal}
\end{equation}
Here, $\rm EG_{a+g}$ denotes only the combined population of the aGg$'$ and gGg$'$ conformers and is not intended to represent the total EG population over all conformational states.

The CH$_3$OH-normalised column-density ratios are listed in
Table~\ref{tab:ratios} and shown in Fig.~\ref{fig:ch3oh_ratios}.
The MOM/CH$_3$OH ratio ranges from
$2.94\times10^{-2}$ to $1.45\times10^{-1}$ in MM1 and from
$8.17\times10^{-2}$ to $1.12\times10^{-1}$ in MM2. The corresponding mean values are $8.67\times10^{-2}$ and $9.37\times10^{-2}$, respectively, showing that MOM remains at a comparable level relative to CH$_3$OH in the two components.

In contrast, the EG$_{\rm a+g}$/CH$_3$OH ratio shows a markedly lower abundance relative to CH$_3$OH toward MM2. The mean EG$_{\rm a+g}$/CH$_3$OH ratio decreases from $5.34\times10^{-2}$ in MM1 to $1.48\times10^{-2}$ in MM2, corresponding to a factor of $\sim$3.6. Thus, whereas MOM/CH$_3$OH remains broadly comparable between MM1 and MM2, the summed abundance of the two observed EG conformers relative to CH$_3$OH decreases substantially toward MM2 , directly revealing a different MM1–MM2 behaviour of the two C$_2$H$_6$O$_2$ structural isomers.

\begin{table}[!htp]
\caption{
EG conformer ratio and CH$_3$OH-normalised column-density ratios
toward NGC~6334I.
}
\label{tab:ratios}
\centering
\fontsize{8}{8}\selectfont
\setlength{\tabcolsep}{2pt}
\renewcommand{\arraystretch}{1.05}

\begin{tabular}{lccccc}
\hline
\hline
Position &
\shortstack{aGg$'$/\\gGg$'$} &
\shortstack{MOM/\\CH$_3$OH} &
\shortstack{aGg$'$-EG/\\CH$_3$OH} &
\shortstack{gGg$'$-EG/\\CH$_3$OH} &
\shortstack{EG$_{\rm a+g}$/\\CH$_3$OH}\\
&
($10^{1}$)&
($10^{-1}$) &
($10^{-2}$) &
($10^{-3}$) &
($10^{-2}$) 
\\
\hline
MM1-I     & $1.00\pm0.10$ & $1.10\pm0.34$ & $5.41\pm1.63$ & $5.42\pm1.58$ & $5.93\pm1.79$ \\ 
MM1-II    & $1.06\pm0.17$ & $0.94\pm0.27$ & $4.45\pm1.35$ & $4.22\pm1.28$ & $4.88\pm1.48$ \\ 
MM1-III   & $0.94\pm0.12$ & $0.59\pm0.16$ & $3.69\pm1.09$ & $3.94\pm1.10$ & $4.08\pm1.20$ \\ 
MM1-IV    & $1.13\pm0.11$ & $0.56\pm0.17$ & $5.10\pm1.51$ & $4.50\pm1.35$ & $5.56\pm1.65$ \\ 
MM1-V     & $1.50\pm0.22$ & $1.18\pm0.37$ & $7.07\pm2.08$ & $4.71\pm1.30$ & $7.55\pm2.21$ \\ 
MM1-VI    & $1.02\pm0.11$ & $0.29\pm0.08$ & $6.05\pm1.66$ & $5.95\pm1.65$ & $6.62\pm1.83$ \\ 
MM1-VII   & $1.05\pm0.11$ & $1.06\pm0.41$ & $5.84\pm1.72$ & $5.59\pm1.60$ & $6.39\pm1.88$ \\ 
MM1-VIII  & $1.04\pm0.13$ & $0.63\pm0.22$ & $3.58\pm1.05$ & $3.45\pm0.95$ & $3.92\pm1.14$ \\ 
MM1-IX    & $2.30\pm0.36$ & $1.45\pm0.43$ & $2.99\pm0.85$ & $1.30\pm0.39$ & $3.12\pm0.88$ \\ 
MM2-I     & $1.79\pm0.28$ & $1.12\pm0.36$ & $2.82\pm0.88$ & $1.58\pm0.46$ & $2.98\pm0.93$ \\ 
MM2-II    & $2.12\pm0.34$ & $0.82\pm0.30$ & $0.77\pm0.29$ & $0.37\pm0.12$ & $0.81\pm0.30$ \\ 
MM2-III   & $1.10\pm0.22$ & $0.88\pm0.27$ & $0.60\pm0.18$ & $0.54\pm0.17$ & $0.65\pm0.20$ \\ 
\hline
\end{tabular}

\tablefoot{
The quoted uncertainties in the CH$_3$OH-normalised
column-density ratios include the uncertainty associated
with the adopted $^{16}$O/$^{18}$O ratio, which is common
to all CH$_3$OH-normalised measurements.
}
\end{table}

\begin{figure}[!htp]
\centering
\includegraphics[width=0.4\textwidth]{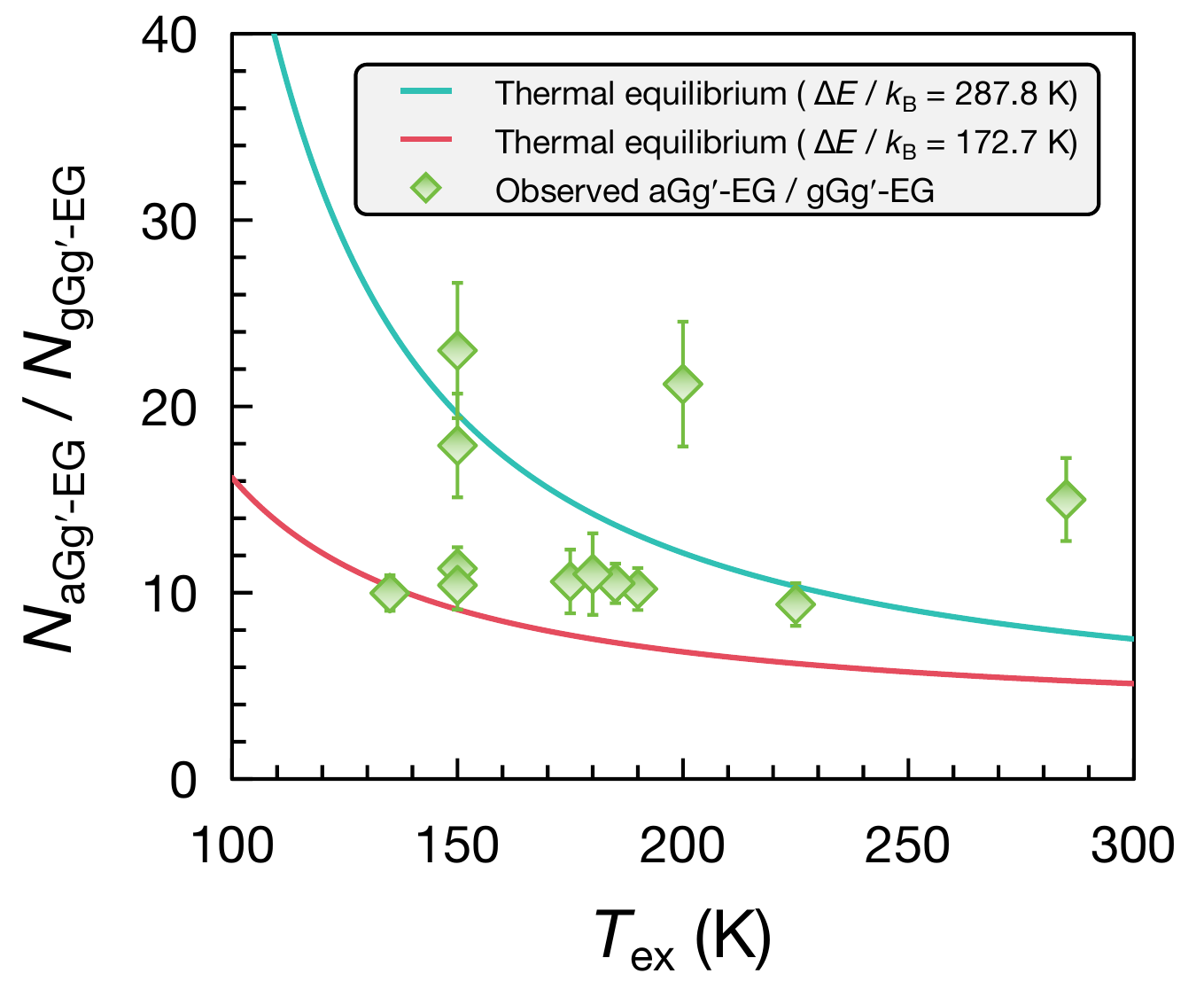}
\caption{
Observed $N_{aGg'\text{-EG}}/N_{gGg'\text{-EG}}$
ratios as a function of $T_{\rm ex}$.
The curves show the CDMS-based thermal-equilibrium
reference and the DFT-based sensitivity reference
described in Sect.~2.3.
The two references differ only in the adopted
conformational energy separation.
}
\label{fig:conformer_thermal}
\end{figure}

\subsection{EG conformer populations}
\label{sec:conformer_results}

The observed
$N_{\rm aGg'\!-\!EG}/N_{\rm gGg'\!-\!EG}$ ratios range from
9.37 to 22.96 (Table~\ref{tab:ratios}). The four positions with the same adopted $T_{\rm ex}$ = 150 K (MM1-IV, MM1-VIII, MM1-IX, and MM2-I) show conformer ratios ranging from 11.32 to 22.96, differing by more than a factor of two. This spread at a common adopted excitation temperature shows that the conformer ratio is not determined by $T_{\rm ex}$ alone. Across the full sample, no monotonic dependence of the conformer ratio on $T_{\rm ex}$ is apparent (Fig.~\ref{fig:conformer_thermal}).

The measured conformer ratios do not follow the CDMS-based thermal-equilibrium reference across the sampled temperature range. Using the DFT-based sensitivity reference changes the predicted ratios but does not alter this conclusion. The observed conformer populations are therefore not fully described by a single thermal-equilibrium relation over the 12 positions.

\section{Discussion}
\label{sec:dis}

The conformer and structural-isomer comparisons provide
complementary constraints on the C$_2$H$_6$O$_2$ chemistry
of NGC~6334I.
The conformer analysis places an important constraint on
how the aGg$'$/gGg$'$ ratio should be interpreted.
The excitation temperature adopted in the LTE analysis
characterises the rotational excitation of the emitting
gas, but need not represent the temperature controlling
the conformer populations.
Unresolved thermal structure and incomplete conformer
interconversion may further decouple the observed
population ratio from a simple equilibrium expectation.
The two thermal-equilibrium references in Fig.~7 reflect
different estimates of the intrinsic conformational
energy separation rather than different physical
environments.
Although environmental conditions, such as gas density
and radiation field, may influence conformational
interconversion and hence the relative conformer
populations, the observed variations cannot be directly
attributed to changes in the intrinsic energy separation.
The present measurements do not allow these environmental
effects to be distinguished.
\citet{Coutens2015} found that the available EG conformer
abundance estimates toward IRAS~16293 were consistent
with thermal equilibrium at 300~K.
\citet{Bogelund2019} reported an aGg$'$/gGg$'$ ratio
of 1.2 toward AFGL~4176, comparable to that in
IRAS~16293 but lower than those in Orion~KL
(2.3--2.5).
Our spatially resolved measurements further reveal
substantial variations in the conformer ratio within
a single star-forming region, even among positions
with the same adopted $T_{\rm ex}$.
The aGg$'$/gGg$'$ ratio should therefore be regarded as
a probe of conformational and thermal processing rather
than as a direct thermometer.

At the same time, the coherent behaviour of aGg$'$-EG and gGg$'$-EG shows that variations in their internal population ratio do not dominate the larger-scale differentiation between EG and MOM. This motivates the use of EG$_{\rm a+g}$ as an observational measure of the combined population of the two detected EG conformers when comparing the two C$_2$H$_6$O$_2$ structural isomers. In this representation, the MOM-EG difference cannot be reduced to redistribution between the two observed EG conformers. The CH$_3$OH-normalised comparison therefore provides an observational distinction between conformer redistribution within EG and the partitioning between the two C$_2$H$_6$O$_2$ structural isomers. The normalised ratios alone, however, do not identify whether this difference originates from changes in EG, CH$_3$OH, or both.

A chemically distinct response of MOM and EG is plausible
because the two structural isomers enter the
methanol-related ice network through different radical
chemistry.
A connection between MOM and methanol was already
considered following the first interstellar detection
of MOM toward NGC~6334I \citep{McGuire2017}.
Laboratory experiments by \citet{Zhu2019} demonstrated
the formation of both MOM and EG in irradiated methanol
ice through distinct radical recombination pathways.
These authors also discussed the more compact emission
of EG relative to MOM in NGC~6334I, a spatial contrast
that is further quantified in this work through
conformer-resolved column densities and
CH$_3$OH-normalised ratios.
Laboratory experiments have subsequently demonstrated
MOM formation through recombination of CH$_3$O and
CH$_2$OH radicals during CO/H$_2$CO hydrogenation
chemistry \citep{He2022}.
EG is also produced within the
CO--H$_2$CO--CH$_3$OH network, but its low-temperature
chemistry involves H-atom addition and abstraction
reactions and intermediates such as HCO and CH$_2$OH
\citep{Fedoseev2015,Chuang2016}.
Their common connection to methanol-related ice
chemistry therefore does not imply identical formation
efficiencies or identical responses to subsequent
processing.

The hot-core models of \citet{Garrod2022} provide a quantitative framework for assessing this differential response to thermal evolution. In their final models, approximately 98-99\% of the positive formation of MOM occurs below 10 K during the late-collapse stage, predominantly through nondiffusive CH$_3$O+CH$_2$OH chemistry. Accordingly, the modelled MOM/CH$_3$OH ratio varies only modestly among the fast, medium, and slow warm-up cases, from 1.3$\times$10$^{-2}$ to 9.8$\times$10$^{-3}$ and 7.7×10-3, respectively. EG shows a much stronger dependence on warm-up history: its modeled abundance relative to CH$_3$OH decreases from 5.5$\times$10$^{-3}$ in the fast model to 1.0$\times$10$^{-3}$ in the medium model and 2.7$\times$10$^{-7}$ in the slow model. This decline is associated mainly with prolonged processing during water-ice desorption. Because EG remains grain-bound to higher temperatures, a slower warm-up increases its residence time in this regime, allowing continued radical attack and H-addition/abstraction chemistry within the glyoxal–glycolaldehyde–EG network.

The contrasting warm-up sensitivities predicted for MOM and EG are qualitatively consistent with the observed structural-isomer behaviour in NGC 6334I. In particular, the comparable MOM/CH$_3$OH ratios in MM1 and MM2 and the lower EG$_{\rm a+g}$/CH$_3$OH ratios toward MM2 are consistent with EG being more sensitive than MOM to warm-up and ice-desorption processing. This comparison remains qualitative. The \citet{Garrod2022} models adopt a generic hot-core physical evolution, treat EG as a whole rather than resolving the conformers. They therefore provide a plausible chemical mechanism rather than a unique warm-up history for MM1 or MM2. Taken together, the conformer-resolved, spatial, and CH$_3$OH-normalised analyses indicate that the local C$_2$H$_6$O$_2$ differentiation in NGC 6334I retains information on pathway-dependent chemistry and thermal processing rather than reflecting a simple scaling of the methanol-related chemical reservoir.

\section{Summary}
\label{sec:sum}

We investigated CH$_3$OCH$_2$OH (MOM) and the aGg$'$ and gGg$'$ conformers of ethylene glycol (EG) toward 12 positions in NGC 6334I using ALMA Band 6 observations. Molecular column densities were derived through a uniform LTE analysis, with CH$_3$OH inferred independently from CH$_3$$^{18}$OH and used as a common chemical reference. For the structural-isomer comparison, EG$_{\rm a+g}$ denotes the summed column density of the two observed EG conformers. The main results are summarized as follows.

\begin{enumerate}

\item
MOM and both EG conformers are detected at all 12 positions. The mean MOM/CH$_3$OH ratio is comparable between MM1 and MM2, 8.67$\times$10$^{-2}$ and 9.37$\times$10$^{-2}$, respectively, whereas the mean EG$_{\rm a+g}$/CH$_3$OH ratio decreases from 5.34$\times$10$^{-2}$ to 1.48$\times$10$^{-2}$. The enhanced MOM-to-EG contrast toward MM2 is therefore associated primarily with lower EG$_{\rm a+g}$/CH$_3$OH ratios rather than with higher MOM/CH$_3$OH ratios.

\item
The observed aGg$'$/gGg$'$ ratios range from 9.37 to 22.96 and show no monotonic dependence on $T_{\rm ex}$, with ratios spanning 11.32 to 22.96 even among positions with the same adopted $T_{\rm ex}$ = 150 K. The measurements do not follow the CDMS-based thermal-equilibrium reference, and this conclusion is robust to the DFT-based sensitivity test. 

\item
The two observed EG conformers exhibit closely similar spatial distributions and strongly correlated column densities  ($r$ = 0.97), whereas MOM shows a more prominent MM2 component. Together with the lower EG$_{\rm a+g}$/CH$_3$OH ratios toward MM2, this argues against redistribution between the two observed EG conformers as the primary origin of the MOM–EG differentiation.

\item
Comparison with laboratory studies and hot-core chemical models  provides a plausible framework in which MOM and EG follow different radical pathways and respond differently to subsequent thermal processing. The stronger warm-up sensitivity predicted for EG is qualitatively consistent with the lower EG$_{\rm a+g}$/CH$_3$OH ratios toward MM2, although the present observations do not uniquely constrain the underlying warm-up history.

\end{enumerate}

By separating the internal conformer population of EG from the structural-isomer behaviour of MOM and EG, these results indicate that the C$_2$H$_6$O$_2$ differentiation in NGC 6334I retains information on pathway-dependent formation and thermal processing rather than reflecting a simple scaling of the methanol-related chemical reservoir.

\section*{Data availability} \label{sec:sec6}
This work makes use of the following ALMA data: ADS/JAO.ALMA \#2021.1.00713.S. The raw data are available from the ALMA Science Archive (\url{https://almascience.nao.ac.jp/aq}) by entering
the project codes listed above. ALMA is a partnership of ESO (representing its member states), NSF (USA), and NINS (Japan), together with NRC (Canada), MOST and ASIAA (Taiwan, China), and KASI (Republic of Korea), in cooperation with the Republic of Chile. The Joint ALMA Observatory is operated by ESO, AUI/NRAO, and NAOJ. 
Supplementary spectra showing the observed and synthetic
LTE spectra of MOM and both EG conformers toward
MM2-I, MM2-II, and MM2-III are available through
Zenodo at
\url{https://doi.org/10.5281/zenodo.24603111}.

\begin{acknowledgements}
We are grateful for support from the National SKA Program of China (No. 2025SKA0120100), National Natural Science Foundation of China (Grant No. W2512014), Fundamental Research Funds for the Central Universities (Grant No. 2025CDJ-IAISYB-060), and Postdoctoral Fellows Excellence Support Program (Grant No. 2404013554893087). 
\end{acknowledgements}

\bibliographystyle{aa} 
 \bibliography{NGC6334I-C2H6O2} 

\appendix
\twocolumn

\section{Optically thick transitions of aGg$'$-EG}
\label{app:agg_thick}

\begin{figure}[!htp]
\centering
\includegraphics[width=0.5\textwidth]{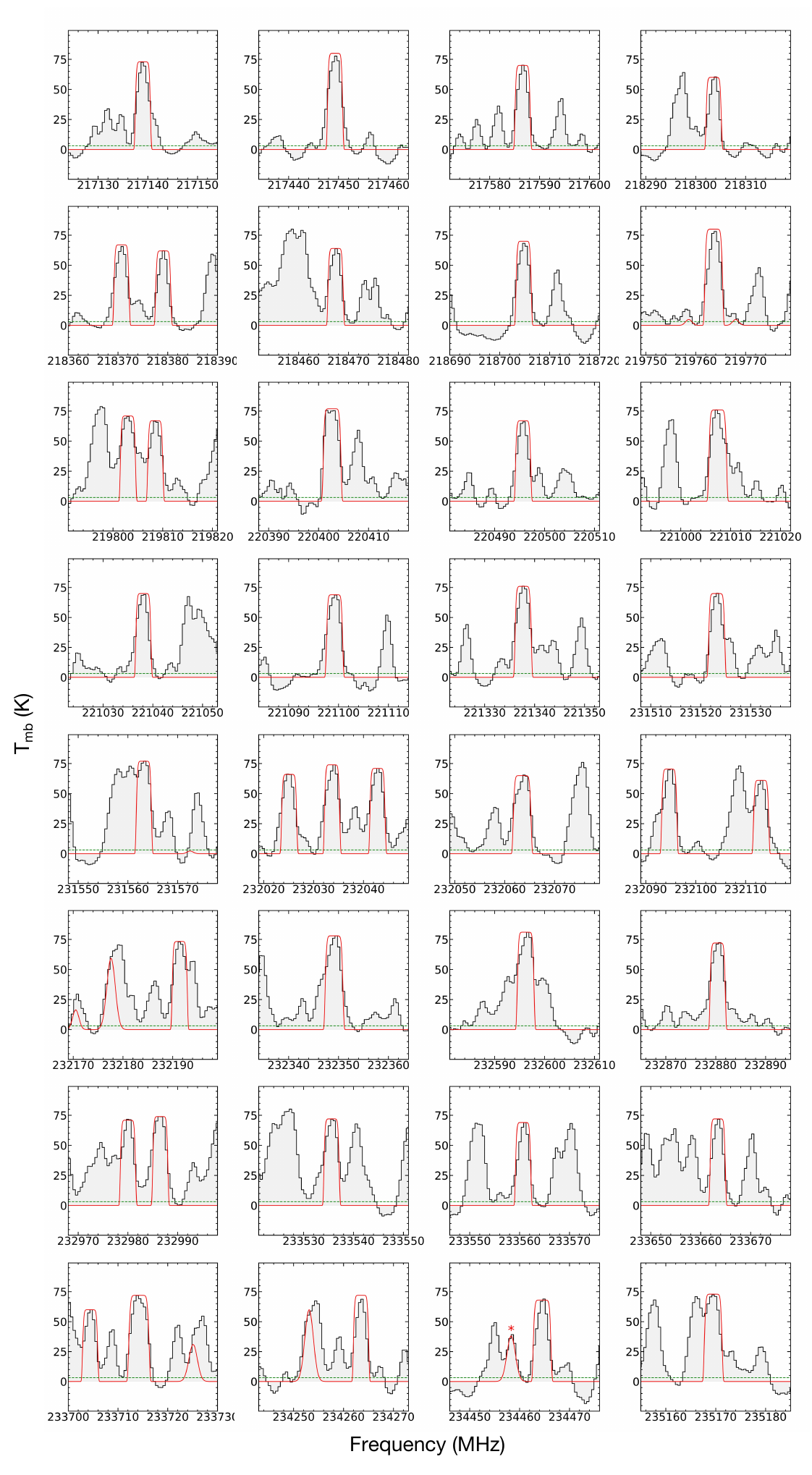}
\caption{
Optically thick transitions of aGg$'$-EG toward MM1-VIII. The observed spectra and the synthetic LTE spectra are shown in black and red, respectively, and the green dashed lines indicate the $3\sigma$ noise levels. These transitions were excluded from the column-density determination and are shown only as consistency checks on the LTE model constrained by the optically thin transitions.
}
\label{fig:agg_thick}
\end{figure}

Fig. \ref{fig:agg_thick} shows representative optically thick transitions of aGg$'$-EG toward MM1-VIII. These transitions were excluded from the column-density determination because their intensities are less sensitive to column density once the emission becomes optically thick. They are shown only as consistency checks on the LTE model derived from the optically thin transitions presented in Fig.~\ref{fig:spec_agg_thin}. The synthetic spectra reproduce the overall locations and profiles of the optically thick features without requiring additional adjustment of the model parameters.

\section{Representative CH$_3$$^{18}$OH spectra}
\label{app:ch3oh18}

\begin{figure}[!]
\centering
\includegraphics[width=0.5\textwidth]{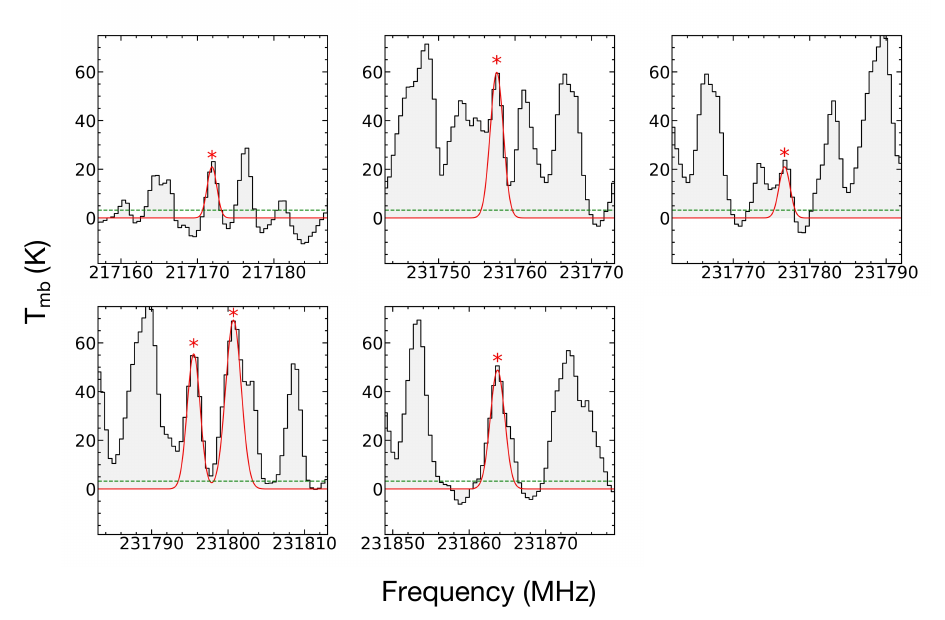}
\caption{
Representative spectra of CH$_3$$^{18}$OH toward MM1-VIII. The observed and synthetic LTE spectra are shown in black and red, respectively. The green dashed lines indicate the $3\sigma$ noise levels. Transitions marked with an asterisk were used in the \texttt{ADJUST} column-density determination.
}
\label{fig:ch3oh18}
\end{figure}

Fig.~\ref{fig:ch3oh18} shows representative CH$_3$$^{18}$OH transitions toward MM1-VIII. These transitions illustrate the spectral quality and LTE modelling used to derive the CH$_3$$^{18}$OH column densities adopted for the CH$_3$OH reference measurements in Sect.~\ref{sec:analysis}. The selected lines are detected above the local noise level and are unblended or only minimally blended. The synthetic spectra reproduce the observed line profiles well using the LTE parameters adopted for CH$_3$$^{18}$OH at this position.

\section{Excitation-temperature sensitivity of the EG conformer ratio}
\label{app:Tex}

\begin{figure*}[!htp]
\centering
\includegraphics[width=0.9\textwidth]{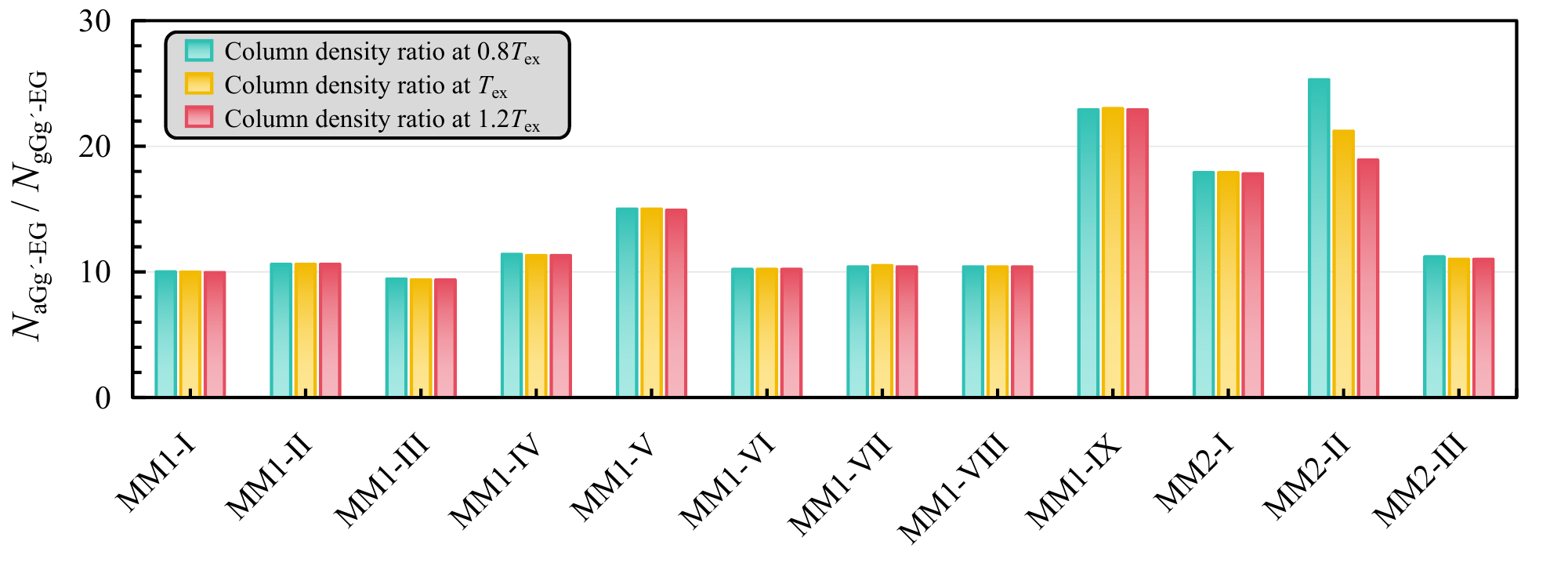}
\caption{
$N_{\rm aGg'-EG}$/$N_{\rm gGg'-EG}$ ratios derived
for the 12 extraction positions in the
excitation-temperature sensitivity test.
The three bars at each position correspond to
$0.8T_{\rm ex}$, $T_{\rm ex}$, and $1.2T_{\rm ex}$,
respectively.
}
\label{fig:Tex-ratio}
\end{figure*}

Fig.~\ref{fig:Tex-ratio} shows the position-by-position
results of the excitation-temperature sensitivity test
described in Sect.~\ref{sec:analysis}.
The three estimates at each position remain closely
grouped, with a maximum relative
deviation of approximately 1.1\% from the ratio
obtained at the adopted $T_{\rm ex}$, whereas the
differences among positions are substantially larger.
Thus, the variations introduced by changing the adopted
excitation temperature over the tested range do not
alter the observed position-to-position pattern of
the aGg$'$/gGg$'$ ratio.

\section{Quantum-chemical conformational energy separation of EG}
\label{app:qchem}

To provide an independent estimate of the energy
separation between the aGg$'$ and gGg$'$ conformers
of EG, quantum-chemical calculations were performed
using Gaussian 16 \citep{Frisch2016}.
The geometries of both conformers were fully optimised
at the B2PLYP-D3(BJ)/aug-cc-pVTZ level.
Harmonic frequency calculations at the same level
confirmed that the optimised structures correspond
to true minima and provided the corresponding
zero-point energies.

For each conformer, the zero-point-energy-corrected
energy was defined as \citep{Ochterski2000}:
\begin{equation}
E_{0,i}=E_{{\rm el},i}+E_{{\rm ZPE},i},
\end{equation}
where $E_{\rm el}$ and $E_{\rm ZPE}$ are the electronic energy and the zero-point vibrational energy, respectively, both taken from the quantum-chemical calculations at the B2PLYP-D3(BJ)/aug-cc-pVTZ level.
The conformational energy separation was then
expressed in temperature units as
\begin{equation}
\frac{\Delta E}{k_{\rm B}}
=
\frac{E_{0,g}-E_{0,a}}{k_{\rm B}},
\end{equation}
where the subscripts ``a'' and ``g'' refer to
aGg$'$-EG and gGg$'$-EG, respectively.

The resulting zero-point-energy-corrected
conformational energy separation is
$\Delta E/k_{\rm B}=172.7$~K
(Table~\ref{tab:qchem}).
This value is used in Sect.~2.3 for the DFT-based
sensitivity test of the predicted conformer ratio.

\begin{table}[!htp]
\caption{
Zero-point-energy-corrected relative energies of the two observed
EG conformers.
}
\label{tab:qchem}
\centering
\begin{tabular}{lc}
\hline\hline
Conformer & $\Delta E/k_{\rm B}$ (K) \\
\hline
aGg$'$-EG & 0.0 \\
gGg$'$-EG & 172.7 \\
\hline
\end{tabular}
\tablefoot{
Relative energies are reported with respect to aGg$'$-EG.
}
\end{table}

\section{Correlation between the two observed EG conformers}
\label{app:correlation}

\begin{figure}[!]
\centering
\includegraphics[width=0.45\textwidth]{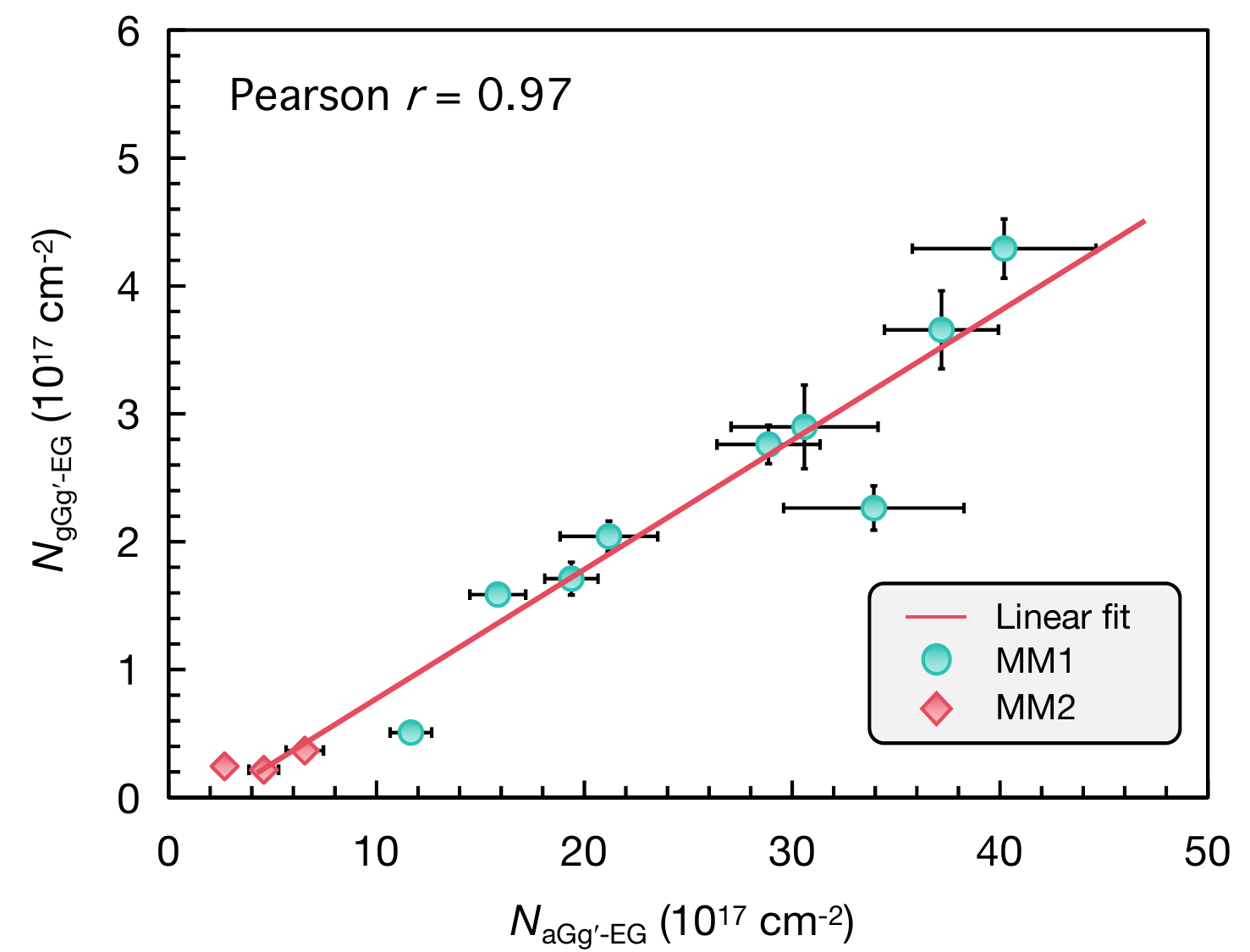}
\caption{
Column densities of aGg$'$-EG versus those of gGg$'$-EG
at the 12 extraction positions.
MM1 and MM2 positions are distinguished by different
symbols, and the error bars indicate the uncertainties
from the LTE fits.
The solid line shows the linear
least-squares fit to the full sample.
}
\label{fig:EG_conformer_correlation}
\end{figure}

Fig.~\ref{fig:EG_conformer_correlation} shows the position-by-position correlation between the column densities of aGg$'$-EG and gGg$'$-EG. The Pearson correlation coefficient was calculated as
\begin{equation}
r = \frac{\sum_{i=1}^{n} (X_{1,i} - \bar{X_1})(X_{2,i} - \bar{X_2})}{\sqrt{\sum_{i=1}^{n} (X_{1,i} - \bar{X_1})^2 \sum_{i=1}^{n} (X_{2,i} - \bar{X_2})^2}}
\label{eq:equation5}
\end{equation}
where $X_{\rm 1}$ and $X_{\rm 2}$ denote the column densities of aGg$'$-EG and gGg$'$-EG, respectively, and $\bar{X_1}$ and $\bar{X_2}$ are their corresponding mean values. The full sample gives $r$ = 0.97. When the calculation is restricted to the nine MM1 positions, the correlation remains strong, with $r$ = 0.93, showing that the close correspondence between the two conformers is not driven solely by the overall MM1--MM2 separation.

\end{document}